\documentclass[11pt]{amsart}

\usepackage[margin=1.1in]{geometry}
\usepackage{amssymb,amsmath,amsthm}
\usepackage{booktabs}
\usepackage{array}
\newcolumntype{P}[1]{>{\raggedright\arraybackslash}p{#1}}
\usepackage{url}
\usepackage[numbers,sort]{natbib}
\usepackage[hidelinks]{hyperref}
\usepackage[breakable]{tcolorbox}

\makeatletter
\def\subsection{\@startsection{subsection}{2}%
  \z@{.5\linespacing\@plus.7\linespacing}{-.5em}%
  {\normalfont\bfseries\boldmath}}
\def\paragraph{\@startsection{paragraph}{4}%
  \z@\z@{-\fontdimen2\font}%
  {\normalfont\itshape}}
\makeatother

\newtcolorbox[auto counter]{expbox}[2]{breakable, colback=black!3,
  colframe=black!45, boxrule=0.5pt, arc=1pt, left=6pt, right=6pt,
  fonttitle=\bfseries\boldmath, coltitle=black, colbacktitle=black!10,
  title={Box~\thetcbcounter. #1}, label={#2}, fontupper=\small, before skip=10pt,
  after skip=10pt}
\newenvironment{fields}{\begin{list}{}{\setlength{\labelwidth}{4.6em}%
  \setlength{\leftmargin}{5.4em}\setlength{\labelsep}{0.8em}%
  \setlength{\itemsep}{2pt}\setlength{\parsep}{0pt}\setlength{\topsep}{0pt}%
  }}{\end{list}}

\newtheorem{theorem}{Theorem}[section]
\newtheorem{proposition}[theorem]{Proposition}
\newtheorem{lemma}[theorem]{Lemma}
\newtheorem{corollary}[theorem]{Corollary}
\theoremstyle{definition}
\newtheorem{definition}[theorem]{Definition}
\theoremstyle{remark}
\newtheorem{remark}[theorem]{Remark}

\newcommand{\lean}[1]{\texttt{#1}}

\title{Small Ramsey numbers in Lean}

\author{Mayank Kejriwal}
\address{University of Southern California}

\date{5 December 2026}

\begin{document}

\begin{abstract}
We present a Lean~4 development, built on Mathlib, that proves the small
two-colour Ramsey numbers $R(3,3)=6$, $R(3,4)=9$, $R(3,5)=14$, $R(4,4)=18$
and $R(3,3,3)=17$ from the definition, together with $R(3,6)=18$, which to
our knowledge had not been formalized before -- its upper bound is proved
without any computer search, by a variant of Cariolaro's argument. We
formalize the Graver--Yackel edge-counting method, which yields 131
non-trivial minimum-edge bounds for triangle-free graphs automatically,
show that counting alone cannot prove $R(3,7)\le 23$, and formalize Graver
and Yackel's proof of $R(3,7)=23$ except for its two long parts, which
enter as explicit hypotheses. For lower bounds, a clique search with a
machine-checked soundness proof lets the Lean kernel, using only Lean's
three standard axioms, check seven published witness graphs on up to 58
vertices; compiled evaluation checks eleven more, on up to 173 vertices,
including recent graphs found by AlphaEvolve. Finally, we record a series
of inexpensive experiments aimed at improving published lower bounds, from
sweeps of Cayley graphs to random geometric and Hermitian unital graphs.
Although none succeeded, we report their scale and limits so that they
need not be repeated blindly. All code and data are public.

\bigskip
\noindent\emph{In brief:} a computation-free proof of $R(3,6)=18$,
kernel-checked lower-bound witnesses, and some experiments that did not
improve any bound.

\bigskip
\noindent\emph{No result in this paper is a new bound on any Ramsey number.}
\end{abstract}

\maketitle

% ===========================================================================
\section{Introduction}\label{sec:intro}

Ramsey theory studies a simple but far-reaching phenomenon: every
sufficiently large structure, however it is arranged, contains a large
orderly substructure. Its founding result is Ramsey's theorem of
1930~\cite{Ram}, and its best-known instance concerns graphs. For positive
integers $s,t$ the \emph{Ramsey number} $R(s,t)$ is the least $n$ such that
every graph on $n$ vertices contains a clique of size $s$ or an independent
set of size $t$; equivalently, every colouring of the edges of the complete
graph $K_n$ in red and blue contains a red $K_s$ or a blue $K_t$. Ramsey's
theorem guarantees that these numbers exist, and Erd\H{o}s and
Szekeres~\cite{ES} gave explicit upper bounds for them in 1935.

Ramsey numbers are easy to define and notoriously hard to compute. For each
pair $(s,t)$ the question is finite, but there are $2^{n(n-1)/2}$ graphs on
$n$ labelled vertices, and exhaustive search is out of reach
beyond the smallest cases. Only nine values with $s,t\ge 3$ are known. The
most recent of them, $R(4,5)=25$, was settled in 1995 with the help of a
large computation~\cite{GB,Rad}, and even the diagonal value $R(5,5)$ is known only to
lie between 43 and 46~\cite{Rad}. The subject nevertheless remains active.
Asymptotic bounds have improved markedly in recent
years~\cite{CGMS,MV,MSX}, and lower bounds for small parameters are still
being raised by heuristic search, most recently with the help of AI systems
such as AlphaEvolve~\cite{NaRT}. The known values and bounds are collected
in Radziszowski's dynamic survey~\cite{Rad}; we use revision~18
(24~April~2026) throughout, and every ``published bound'' below refers to
it unless stated otherwise.

Much of what is known about small Ramsey numbers therefore rests on
computation. Exhaustive searches establish upper bounds, and explicit
graphs found by search establish lower bounds. These computations are
usually confirmed by repeating them with independently written programs;
only a few have been checked in a proof assistant (Section~\ref{sec:prior}).
This paper is about that computational side, and is written for a
computational audience. We prove no new bound. Instead we ask how much of
the classical small-value theory can be placed on the smallest trusted base
available, the kernel of the Lean proof assistant, and what that costs in
practice.

This paper has two aims. The first is to make available a Lean~4
formalization of the small Ramsey numbers that have short human proofs,
together with tools for checking lower-bound witnesses inside Lean. The
second is to put on record a set of inexpensive experiments aimed at
improving published lower bounds. All of them failed. We report them
because negative results of this kind are rarely written down, and
because the limits of each experiment determine whether it is worth
repeating at larger scale.

\subsection{Precise claims}\label{sec:claims}

\emph{Certified by the Lean kernel}, in Lean~4 v4.36.0 with Mathlib
v4.36.0, with axiom closure exactly \{\lean{propext},
\lean{Classical.choice}, \lean{Quot.sound}\}:
\begin{itemize}
\item the exact values $R(3,3)=6$, $R(3,4)=9$, $R(3,5)=14$, $R(4,4)=18$,
  $R(3,3,3)=17$ and $R(3,6)=18$;
\item the bounds $23\le R(3,7)\le 24$, $28\le R(3,8)\le 30$,
  $36\le R(3,9)\le 37$, $39\le R(3,10)\le 45$ and $25\le R(4,5)\le 31$,
  and 183 minimum-edge bounds for triangle-free graphs, 131 of them
  non-trivial;
\item $R(3,7)=23$ under two stated hypotheses, (E) and (L)
  (Theorem~\ref{thm:r37cond});
\item the soundness of a clique search (Theorem~\ref{thm:sound}), and
  with it the lower bounds $R(4,6)\ge 36$, $R(5,5)\ge 43$, $R(4,7)\ge
  49$, $R(5,6)\ge 59$, $R(3,10)\ge 40$, $R(3,11)\ge 47$ and $R(3,12)\ge
  53$, by checking published graphs.
\end{itemize}

Table~\ref{tab:claims} lists every claim of the paper, how it is
certified, and its status against the literature, including the results
that are checked only by compiled evaluation, those that are cited rather
than proved, and the checks that were not completed. We claim nothing
else; in particular, no bound in this paper is new.

\begin{table}[ht]
\caption{Every claim of the paper: how it is certified and its status
against the literature. \emph{Kernel}: checked by the Lean kernel with only
the three standard axioms. \emph{Compiled}: checked by compiled evaluation,
which also trusts Lean's compiler.}\label{tab:claims}
\small
\renewcommand{\arraystretch}{1.2}
\begin{tabular}{@{}P{0.37\textwidth}P{0.16\textwidth}P{0.41\textwidth}@{}}
\toprule
Claim & Certified by & Status against the literature \\
\midrule
$R(3,3)$, $R(3,4)$, $R(3,5)$, $R(4,4)$, $R(3,3,3)$ & Kernel & Known values; formalized before~\cite{Meh,NSZ,LiB}. \\
$R(3,6)=18$, without computer search & Kernel & Known value~\cite{Ker}; variant of~\cite{Car}. No earlier formal proof found; best earlier formal bound $\le 19$~\cite{LiB}. \\
Bounds on $R(3,7),\dots,R(3,10)$, $R(4,5)$; 131 minimum-edge bounds & Kernel & Method of~\cite{GY}; all weaker than published bounds. \\
Counting alone cannot give $R(3,7)\le 23$ (Prop.~\ref{prop:r37}) & Paper proof & Elementary; stated for completeness. \\
$R(3,7)=23$ from hypotheses (E), (L) (Thm.~\ref{thm:r37cond}) & Kernel, conditional & Known value~\cite{GY}. (E) and (L) are cited from~\cite{GY,Kal}, not proved. \\
Soundness of the clique search (Thm.~\ref{thm:sound}) & Kernel & New Lean code; standard algorithm. \\
Seven witness graphs, $R(4,6)\ge 36$ to $R(3,12)\ge 53$ (Table~\ref{tab:witness}) & Kernel & Graphs of Exoo~\cite{ExooWeb} and of~\cite{NaRT}. No earlier proof-assistant check found; most checked before by unverified programs~\cite{LiB}. \\
Eleven witness graphs, $R(3,12)\ge 53$ to $R(4,16)\ge 174$ (Table~\ref{tab:witness}) & Compiled & Graphs of Exoo~\cite{ExooWeb} and of~\cite{NaRT,AEgit}. \\
Kernel checks of $R(3,13)\ge 61$, $R(4,9)\ge 73$; five witnesses on 110--243 vertices & Not completed & See Section~\ref{sec:witness}; the first two are certified by compiled evaluation. \\
$R(7,16)\ge 633$ (Cor.~\ref{cor:r716}) & Paper proof & Two-line consequence of~\cite{Rad,NaRT}. \\
Experiments (Section~\ref{sec:neg}) & Unverified programs & No bound improved. \\
\bottomrule
\end{tabular}
\end{table}

\subsection{Organisation}
Section~\ref{sec:prior} reviews related work, and Section~\ref{sec:setup}
gives the Lean definitions and the trust model. For completeness,
Appendix~\ref{app:prelim} states the problem and every definition used in
the paper formally, and explains the Lean notions involved, so that the
paper can be read without prior knowledge of Ramsey theory or of Lean.
Section~\ref{sec:upper} contains the upper bounds and exact values: the
short classical proofs, the proof of $R(3,6)\le18$ in full, the
edge-counting method and the conditional proof of $R(3,7)=23$.
Section~\ref{sec:lower} describes the verified witness checker, its
results and a corollary from published inequalities. Section~\ref{sec:neg}
is the catalogue of experiments, and Section~\ref{sec:concl} concludes and
lists open directions. The code and data are described at the end.

% ===========================================================================
\section{Related work}\label{sec:prior}

We review formal proofs of small Ramsey numbers, certificate-based
verification of combinatorial computations, and existing checks of
lower-bound graphs. Our literature searches covered Lean, Isabelle
(including the Archive of Formal Proofs), Coq/Rocq and the HOL family; they
were last repeated on 30 November 2026, and the Leaps in Bounds entries
were checked again on 1 December 2026.

\subsection{Formal proofs of small Ramsey numbers}
Table~\ref{tab:prior} lists the formal developments we found. The
classical values $R(3,3)=6$, $R(3,4)=9$, $R(4,4)=18$ and $R(3,3,3)=17$ were
proved in Lean~3 by Mehta~\cite{Meh}, and in Lean~4 by Narv\'aez,
Song and Zhang~\cite{NSZ}, who also proved $R(3,5)=14$. Gauthier and
Brown~\cite{GB} verified $R(4,5)=25$ in HOL4, replaying the large
computation behind the upper bound inside the HOL4 kernel. Song and
Narv\'aez~\cite{SN} formalize parts of Graver and Yackel's edge-counting
framework~\cite{GY} in Lean~4, towards the SAT encodings of~\cite{LDBG};
in their development the upper bounds $R(3,6)\le 18$ and $R(3,7)\le 23$
and several minimum-edge bounds are stated as axioms.

The public tracker Leaps in Bounds~\cite{LiB} holds Lean proofs of $R(3,3)=6$, of
$R(3,3,3)\le 17$, and of the upper bounds given by the Erd\H{o}s--Szekeres
recurrence with the parity improvement, among them $R(3,6)\le 19$; these
were added in October and November 2026. The Archive of Formal Proofs for
Isabelle contains general Ramsey bounds, for example the exponential
improvement of the diagonal upper bound by Campos, Griffiths, Morris and
Sahasrabudhe~\cite{CGMS}, but as far as we found no small exact values, and
Mathlib contains Ramsey-type theorems in other settings but no small Ramsey
numbers.

We found no formal proof of $R(3,6)=18$, and none of any value
$R(3,k)$ with $k\ge 6$ other than through the SAT certificates discussed
next; the one Lean development that states $R(3,6)\le 18$ takes it as an
axiom.

\subsection{Certificates and verified computation}
Several recent works check large combinatorial computations through
certificates, rather than by trusting the search that produced them. Li,
Duggan, Bright and Ganesh~\cite{LDBG} produced independently checkable
certificates, combining SAT solving with computer algebra, for $R(3,8)=28$
and $R(3,9)=36$; the certificates are not checked inside a proof assistant.
Szeider~\cite{Sze} imports SAT certificates (LRAT) into Lean as theorems by
compiled evaluation of Lean's verified checker, with $R(3,3)=6$ and
$R(4,4)=18$ among his examples. Jeong, Park, Hyun, Oum and
Yang~\cite{JPHOY} formalize Razborov's flag algebras in Lean~4 and turn
semidefinite-programming certificates into kernel-checked proofs of
Tur\'an-type density bounds; their work does not treat Ramsey numbers but
is the closest precedent for checking external certificates in Lean. Our
witness checks follow the same pattern for lower bounds: the certificate is
the graph itself, and the checker is a clique search proved sound in Lean
and run either by the kernel or as compiled code, the same two trust
levels that Szeider's tool offers.

\subsection{Unverified checks of witness graphs}
Published lower-bound graphs are usually checked by conventional
programs. Leaps in Bounds~\cite{LiB} checks graph certificates with such a
program; on 1 December 2026 it held certificates for eleven of the graphs
in Table~\ref{tab:witness}: Exoo's witnesses for $R(4,6)$, $R(5,5)$,
$R(4,7)$, $R(3,10)$ and $R(3,11)$, and the AlphaEvolve witnesses for
$R(3,12)$, $R(3,13)$, $R(3,15)$, $R(4,13)$, $R(4,14)$ and $R(4,15)$. Two
further public projects re-check the AlphaEvolve graphs, each with two
independently written programs~\cite{Tol,ZW}. None of these programs is
formally verified.

\begin{table}[ht]
\caption{Earlier formal and certificate-based work on small Ramsey
numbers. ``Compiled'' means compiled evaluation, which also trusts the
compiler.}\label{tab:prior}
\small
\renewcommand{\arraystretch}{1.2}
\begin{tabular}{@{}P{0.2\textwidth}P{0.1\textwidth}P{0.36\textwidth}P{0.26\textwidth}@{}}
\toprule
Work & System & Ramsey results & How checked \\
\midrule
Mehta~\cite{Meh} & Lean~3 & $R(3,3)$, $R(3,4)$, $R(4,4)$, $R(3,3,3)$ & Kernel \\
Narv\'aez, Song, Zhang~\cite{NSZ} & Lean~4 & The same, and $R(3,5)$ & Kernel; $R(3,3,3)$ compiled \\
Song, Narv\'aez~\cite{SN} & Lean~4 & Parts of Graver--Yackel; $R(3,6)\le 18$, $R(3,7)\le 23$ as axioms & Lower bounds compiled \\
Szeider~\cite{Sze} & Lean~4 & $R(3,3)$, $R(4,4)$ from SAT certificates & Compiled verified LRAT checker \\
Leaps in Bounds~\cite{LiB} & Lean~4 & $R(3,3)$; recurrence upper bounds, e.g.\ $R(3,6)\le 19$; $R(3,3,3)\le 17$ & Lean \\
Gauthier, Brown~\cite{GB} & HOL4 & $R(4,5)=25$ & HOL4 kernel, SAT proofs replayed \\
Li, Duggan, Bright, Ganesh~\cite{LDBG} & none & $R(3,8)=28$, $R(3,9)=36$ & Independent certificate checking \\
This paper & Lean~4 & Table~\ref{tab:claims} & Kernel; witnesses also compiled \\
\bottomrule
\end{tabular}
\end{table}

% ===========================================================================
\section{Preliminaries}\label{sec:setup}

This section gives the Lean definitions and the trust model. The
mathematical definitions, the basic facts used in the proofs and a short
account of the Lean notions involved are stated in full in
Appendix~\ref{app:prelim}.

\subsection{Definitions}

Lean represents a red/blue colouring of $K_n$ as a simple graph $G$ on
$\mathrm{Fin}\,n$, with red edges the edges of $G$ and blue edges those of
the complement $G^c$:
\begin{verbatim}
def RamseyProp (s t n : Nat) : Prop :=
  forall G : SimpleGraph (Fin n),
    Not (G.CliqueFree s) \/ Not ((compl G).CliqueFree t)
noncomputable def ramsey (s t : Nat) : Nat := sInf {n | RamseyProp s t n}
\end{verbatim}
We prove that \lean{RamseyProp s t n} holds for some $n$ (Ramsey's
theorem), that it is monotone in $n$, and the recurrence
$R(s+1,t+1)\le R(s,t+1)+R(s+1,t)$ with the usual improvement by one when
both terms are even. An upper bound $R(s,t)\le n$ is a proof of
\lean{RamseyProp s t n}; a lower bound $R(s,t)>n$ is a proof of its
negation, which amounts to exhibiting one graph.

\subsection{Trust model}
Every theorem in Section~\ref{sec:upper} and every
result labelled \emph{kernel} in Table~\ref{tab:witness} depends only on
Lean's three standard axioms, \lean{propext}, \lean{Classical.choice} and
\lean{Quot.sound}, as reported by \lean{\#print axioms}. Their correctness
rests on the Lean kernel alone. Large finite checks are done by
\lean{decide +kernel}, which makes the kernel evaluate a Boolean function;
the kernel uses arbitrary-precision arithmetic for natural-number
operations, so this is efficient as long as the function is written with
primitive recursors (Section~\ref{sec:witness}).

Results labelled \emph{compiled} use \lean{native\_decide}: the Boolean
function is compiled to native code and run, and the result is admitted as
an axiom. \lean{\#print axioms} then lists an extra axiom for each such
check (named \lean{\dots native\_decide.ax\_1\_1}). These results also
trust the Lean compiler and runtime. We keep the two kinds separate
throughout.

% ===========================================================================
\section{Upper bounds and exact values}\label{sec:upper}

\subsection{The small exact values}\label{sec:exact}

The proofs of $R(3,3)\le 6$, $R(3,4)\le 9$, $R(3,5)\le 14$, $R(4,4)\le 18$
and $R(3,3,3)\le 17$ follow Greenwood and Gleason~\cite{GG}: the
recurrence, a parity argument for $R(3,4)$, and pigeonhole for
$R(3,3,3)$. The matching lower bounds are the 5-cycle, circulant graphs on
8 and 13 vertices, the Paley graph on 17 vertices, and the
Greenwood--Gleason colouring of $K_{16}$ built from the field with 16
elements, each checked by a verified clique search. These are standard;
we say no more about them.

\subsection{$R(3,6)=18$}\label{sec:r36}
The lower bound $R(3,6)>17$ is a 17-vertex triangle-free graph with no
independent set of size~6, found by a short search and checked in Lean. For
the upper bound we give the argument in ordinary mathematical language; the
Lean proof (\lean{RamseyR36.lean}, about 700 lines) follows it step by step.

\begin{theorem}\label{thm:r36}
Every triangle-free graph on $18$ vertices has an independent set of size $6$.
\end{theorem}

\begin{proof}
Suppose $G$ is triangle-free on 18 vertices with independence number at
most 5. Write $N(x)$ for the neighbourhood of $x$, $d(x)=|N(x)|$, and
$Q(v)$ for the set of vertices other than $v$ not adjacent to $v$. Because
$G$ is triangle-free, every neighbourhood is independent. We use $R(3,4)=9$
and $R(3,5)=14$.

\emph{Step 1: $4\le d(v)\le 5$ for all $v$.} The upper bound holds because
$N(v)$ is independent. If $d(v)\le 3$ then $|Q(v)|\ge 14$, so $Q(v)$
contains an independent 5-set by $R(3,5)=14$, and adding $v$ gives an
independent 6-set.

\emph{Step 2: if $v\ne w$ are not adjacent, then $|N(v)\cup N(w)|\ge 8$.}
Otherwise at least $18-2-7=9$ vertices are adjacent to neither $v$ nor $w$,
and they contain an independent 4-set by $R(3,4)=9$; adding $v$ and $w$
gives an independent 6-set.

\emph{Step 3: $G$ is $5$-regular, and two distinct non-adjacent vertices
have one or two common neighbours.} Suppose $d(v)=4$ and pick $u\in N(v)$.
By Step~1, $B=N(u)\setminus\{v\}$ has at least 3 elements. No $b\in B$ is
adjacent to any $u'\in N(v)\setminus\{u\}$: such a $b$ is not adjacent to
$v$ (no triangle $v u b$), and $u,u'$ would be two common neighbours of $v$
and $b$, so $|N(v)\cup N(b)|\le 4+5-2=7$, contrary to Step~2. Hence
$(N(v)\setminus\{u\})\cup B$ is independent, and it has at least $3+3=6$
elements, a contradiction. So every vertex has degree 5. For non-adjacent
$v\ne w$, Step~2 gives $|N(v)\cap N(w)|\le 5+5-8=2$, and if $N(v)\cap
N(w)=\emptyset$ then $N(v)\cup\{w\}$ is an independent 6-set.

Fix a vertex $v$; then $|Q(v)|=12$. For $x\in Q(v)$ let
$L(x)=N(x)\cap N(v)$ be its set of \emph{links}; by Step~3, $|L(x)|\in\{1,2\}$.
For $u\in N(v)$ let $B(u)=N(u)\cap Q(v)$, so $|B(u)|=4$. Call $x\in Q(v)$
\emph{private} to $u$ if $L(x)=\{u\}$.

\emph{Counting lemma.} If $T\subseteq N(v)$ and $I\subseteq Q(v)$ is
independent with $L(x)\subseteq T$ for all $x\in I$, then $|I|\le|T|$.
Indeed $(N(v)\setminus T)\cup I$ is independent, of size $5-|T|+|I|$.

\emph{Step 4: private vertices.} Applying the counting lemma with $T=\{u\}$
shows that each $u\in N(v)$ has at most one private vertex. The five
vertices of $N(v)$ send $5\cdot4=20$ edges into $Q(v)$, and each of the 12
vertices of $Q(v)$ receives one or two of them, so exactly $2\cdot12-20=4$
vertices of $Q(v)$ receive one: these are private vertices. Hence at least
four vertices of $N(v)$ own a private vertex. A further application of the
counting lemma (with $T=\{u,u'\}$) shows that if $u$ owns a private vertex
then $|B(u)\cap B(u')|\le1$ for every other $u'\in N(v)$. Call $u'$ a
\emph{non-partner} of $u$ if $B(u)\cap B(u')=\emptyset$. A short count
using these facts gives two vertices $u_1,u_2\in N(v)$, each owning a
private vertex ($a_1$ and $a_2$ respectively), with $u_2$ a non-partner of
$u_1$.

\emph{Step 5: the contradiction.} Let $D$ be the set of vertices adjacent
to none of $v,u_1,u_2$. Then $D\subseteq Q(v)\setminus(B(u_1)\cup
B(u_2))$, and $|D|\ge 12-4-4=4$. We claim $a_1$ is adjacent to every
$d\in D$. Suppose not, and let $T=\{u_1\}\cup L(d)$. Let $I$ consist of
$d$ together with those $b\in B(u_1)$ with $L(b)\subseteq T$. The set $I$
is independent: elements of $B(u_1)$ share the neighbour $u_1$; if such a
$b$ is private it equals $a_1$, which is not adjacent to $d$ by
assumption; otherwise $b$ has a second link $x\in L(d)$, and $b,d$ share
the neighbour $x$. The counting lemma gives $|I|\le|T|$, so at most
$|L(d)|$ elements of $B(u_1)$ have all their links in $T$. Each remaining
element of $B(u_1)$ has a link in $N(v)\setminus(T\cup\{u_2\})$, since
$u_2$ is a non-partner of $u_1$. That set has $5-(|L(d)|+1)-1=3-|L(d)|$
elements ($u_2\notin T$ because $d$ is not adjacent to $u_2$), and each of
its elements shares at most one vertex with $B(u_1)$. So
$|B(u_1)|\le|L(d)|+(3-|L(d)|)=3$, contradicting $|B(u_1)|=4$.

By symmetry $a_2$ is also adjacent to every vertex of $D$. Now $a_1\ne
a_2$ (as $a_1\in B(u_1)$, $a_2\in B(u_2)$ and these are disjoint), and
$a_1,a_2$ are not adjacent because they have a common neighbour in $D$. So
they are distinct non-adjacent vertices with at least four common
neighbours, contradicting Step~3.
\end{proof}

\begin{remark}[Comparison with the literature]
The value $R(3,6)=18$ is due to K\'ery~\cite{Ker}. The proof above was
found without consulting the published proofs and compared afterwards
with two of them.

Graver and Yackel~\cite[Computations I and K]{GY} obtain regularity by
edge counting: a vertex of degree 4 would have a non-neighbourhood that is
a $(3,5)$-graph on 13 vertices, which has exactly 26 edges, and their
counting inequality then fails. They next show that every
non-neighbourhood is a $(3,5)$-graph on 12 vertices with 20 edges and a
determined degree pattern, and conclude by counting pentagons: each
vertex would lie on exactly 52 of them, and $52\cdot18/5$ is not an
integer. Apart from Step~1, our argument shares nothing with theirs.

Cariolaro's short proof~\cite{Car} is much closer. Steps~1, 2 and~4
correspond closely to his first two claims. The proofs differ in Step~3:
Cariolaro uses the uniqueness of the triangle-free graph on 13 vertices
with no independent 5-set, whereas Step~3 above uses only the bound of
Step~2. The final contradiction (Step~5) is also reached differently. The
argument should therefore be read as a variant of Cariolaro's, not as an
independent proof technique. Avoiding the uniqueness result matters for
formalization, since proving uniqueness of the $(3,5)$-critical graph in
Lean would need either a further case analysis or a computer enumeration.
\end{remark}

% ===========================================================================
\subsection{Edge counting}\label{sec:edges}

A \emph{$(3,k)$-graph} is a triangle-free graph with no independent set of
size $k$. Let $e(3,k,n)$ be the least number of edges of a $(3,k)$-graph on
$n$ vertices. In a $(3,k)$-graph the non-neighbourhood $G_x$ of a vertex
$x$ (the vertices other than $x$ not adjacent to $x$) induces a
$(3,k-1)$-graph on $n-1-d(x)$ vertices, and since $G$ is triangle-free,
\begin{equation}\label{eq:gy}
e(G_x)=e(G)-\sum_{u\in N(x)}d(u).
\end{equation}
Summing over $x$ gives the identity of Graver and Yackel~\cite{GY}:
$\sum_x e(G_x)=n\,e(G)-\sum_u d(u)^2$.

We formalize~\eqref{eq:gy} for vertex subsets of one ambient graph, which
avoids constructing subgraphs in Lean. The step used to climb from $k$ to
$k+1$ is the following.

\begin{lemma}[\lean{GY.GY\_step}]\label{lem:step}
Let $S$ be a vertex set of a triangle-free graph, $|S|=n$, write $d(x)$ for
degrees inside $S$ and $E_2$ for the degree sum of $S$. Suppose
$2e(G_x)\ge L(d(x))$ for every $x\in S$, and suppose integers $p,r$ satisfy
$r+nd\le pd+L(d)+2d^2$ for every degree $d$ that occurs. Then $nr\le pE_2$.
\end{lemma}

\begin{proof}
Sum the hypothesis over $x\in S$ and use
$\sum_x\bigl(2e(G_x)+2\sum_{u\in N(x)}d(u)\bigr)=nE_2$ together with
$\sum_x\sum_{u\in N(x)}d(u)=\sum_u d(u)^2$.
\end{proof}

A script searches for multipliers $p,r$ for each pair $(k,n)$; Lean checks
each resulting step. Starting from $(3,3)$-graphs this yields minimum-edge
bounds for $(3,k)$-graphs for $k=4,\dots,9$ and all relevant $n$: 183
theorems, of which 52 are trivial (bound zero) and 131 are not. From them,
\[
R(3,7)\le 24,\quad R(3,8)\le 30,\quad R(3,9)\le 37,\quad R(3,10)\le 45.
\]
The true values are $23$, $28$~\cite{MZ}, $36$~\cite{GR} and, for
$R(3,10)$, the published bounds $40\le R(3,10)\le 41$~\cite{Ang}. The
ladder falls behind the true minimum-edge numbers from $(3,6)$-graphs on 17
vertices onwards (it proves $e(3,6,17)\ge 38$, whereas the true value is
$e(3,6,17)=40$~\cite{GY,GoeR}), and the
shortfall compounds at each level.

For example, $R(3,7)\le 24$ is obtained as follows. A $(3,7)$-graph on 24
vertices has minimum degree at least $24-R(3,6)=6$ and maximum degree at
most 6, so it is 6-regular with 72 edges; by~\eqref{eq:gy} each $G_x$ is a
$(3,6)$-graph on 17 vertices with $72-36=36$ edges, fewer than the ladder's
bound.

\subsection{The limit of counting at $R(3,7)$}
Even the exact values of $e(3,6,n)$ do not give $R(3,7)\le 23$ through
\eqref{eq:gy} alone.

\begin{proposition}\label{prop:r37}
Let $G$ be a hypothetical $(3,7)$-graph on $23$ vertices. The summed
Graver--Yackel inequality $\sum_x e(3,6,22-d(x))\le 23\,e(G)-\sum_u d(u)^2$,
with the exact values $e(3,6,16)=32$ and $e(3,6,17)=40$, is satisfied when
$G$ is $6$-regular. It excludes every degree sequence except those with
$0$ or $2$ vertices of degree $5$ and the rest of degree $6$.
\end{proposition}

\begin{proof}
All degrees lie in $\{5,6\}$: at most 6 since neighbourhoods are
independent, at least $23-R(3,6)=5$. If $a$ vertices have degree 5 then
$2e=138-a$ (so $a$ is even) and $\sum d^2=828-11a$, so the right-hand side
is $759-a/2$. The left-hand side is $40a+32(23-a)=736+8a$. The inequality
holds if and only if $8.5a\le 23$, that is $a\le 2$. With $a=0$ it reads
$736\le 759$.
\end{proof}

Graver and Yackel prove $e(3,6,16)\ge32$ in full~\cite[Computation
M]{GY}. For $e(3,6,17)\ge40$ they say explicitly that they give only a
sketch~\cite[p.~134 and p.~145]{GY}, and they cite Kalbfleisch's computer
construction of all $(3,6)$-graphs on 17 vertices~\cite{Kal} for the full
result. (Note that~\cite{GY} writes $R(x,y)$ for the largest order of an
$(x,y)$-graph, one less than the convention used here; their
``$R(3,7)\le22$'' is our $R(3,7)\le23$.)

\subsection{The structure of the published proof of $R(3,7)\le 23$}\label{sec:r37pub}
We read the proof in~\cite{GY} with formalization in mind. It has four
parts.
\begin{enumerate}
\item \emph{$e(3,6,17)\ge 40$} (pp.~143--145). Arguments in the text exclude a
  vertex of degree 3 and reduce the case of 38 edges to that of 39 edges.
  A graph with 39 edges has seven vertices of degree 4 and ten of degree
  5. The two remaining cases are reduced to the $(3,5)$-graph on 12
  vertices with 20 edges and the $(3,5)$-graph on 11 vertices with 15
  edges. Both graphs are unique; the uniqueness proofs are only
  ``indicated'' in Appendix~B. The final step in each case, that the
  edges to the rest of the graph cannot be added, is stated to be
  possible ``without too much difficulty'' and is not written out.
\item \emph{Regularity} (p.~145). Given $e(3,6,17)\ge 40$, a vertex of
  degree 5 contradicts the counting inequality, so the graph is
  6-regular. With only $e(3,6,17)\ge 38$, which is what our ladder
  proves, this step fails (compare Proposition~\ref{prop:r37}).
\item \emph{Lemmas 4--8} (pp.~146--147). For a fixed vertex $p$ these
  constrain the numbers $r_i(j)$ of non-neighbours of $p$ with $i$ links
  to $N(p)$ and $j$ further neighbours of a given kind. Lemmas~4--6 take
  about a page. Lemmas~7 and~8 are proved in Appendix~A (pp.~157--165) by
  what the authors call a ``long uninteresting case by case
  investigation''.
\item \emph{Counting quadrilaterals} (p.~147). The lemmas force every
  vertex to lie on exactly 18 quadrilaterals, and $18\cdot23/4$ is not an
  integer.
\end{enumerate}
Parts~2 and~4 are short. Part~3 is eight pages of case analysis. Part~1
is incomplete as printed: a full formal proof would need either a
written-out proof of $e(3,6,17)\ge40$, which would itself be new
exposition, or a verified enumeration.

\subsection{A conditional formal proof}
We formalized everything in the argument except the two long parts, which
enter as explicit hypotheses. Call a non-neighbour $q$ of a vertex $p$ an
\emph{$i$-point} (for $p$) if exactly $i$ neighbours of $p$ are adjacent
to $q$.

\begin{theorem}[\lean{ramsey\_3\_7\_of}]\label{thm:r37cond}
Assume
\begin{enumerate}
\item[(E)] every $(3,6)$-graph on $17$ vertices has at least $40$ edges;
\item[(L)] in every $6$-regular $(3,7)$-graph on $23$ vertices, every
  vertex has at least four $3$-points.
\end{enumerate}
Then $R(3,7)=23$.
\end{theorem}

Hypothesis (E) is part~1 above. Hypothesis (L) is what Lemmas~6--8
of~\cite{GY} give, apart from the easy bound of at most four 3-points.
The Lean proof (\lean{RamseyR37.lean}, about 670 lines) consists of the
following steps, each proved in full.
\begin{enumerate}
\item \emph{Regularity}, from (E). Degrees are 5 or 6. If $a\ge1$ vertices
  have degree 5, identity~\eqref{eq:gy} at a vertex $p$ of degree 5 and
  (E) give that $p$ has at least $a/2+1$ neighbours of degree 5. Two
  adjacent vertices of degree 5 have disjoint neighbourhoods, so together
  they would have more than $a$ such neighbours. This is the argument of
  Proposition~3 and Corollary~3 of~\cite{GY}.
\item \emph{Every non-neighbour $q$ of $p$ is an $i$-point with $1\le
  i\le3$.} The lower bound holds because otherwise $N(p)\cup\{q\}$ is
  independent. The upper bound is Lemma~4 of~\cite{GY}, which we
  formalize in full. If $i\ge4$, the vertices adjacent to neither $p$ nor
  $q$ form a $(3,5)$-graph on $9+i$ vertices, so $i=4$ and that graph has
  13 vertices and is 4-regular. Counting degrees then forces 5 edges
  inside $N(p)\cup N(q)$, where at most 4 are possible.
\item \emph{At most six 1-points}~\cite[Remark~2 after
  Proposition~6]{GY}. Two 1-points with the same link, together with the
  other five neighbours of $p$, would be seven independent vertices. Since
  the five edges from each neighbour of $p$ to its non-neighbours total 30,
  the numbers $x_i$ of $i$-points satisfy $x_1+x_2+x_3=16$ and
  $x_1+2x_2+3x_3=30$. Hence $x_1=2+x_3$, so $x_3\le4$, and with (L)
  $(x_1,x_2,x_3)=(6,6,4)$.
\item \emph{Counting quadrilaterals.} The number of quadrilaterals through
  $p$ is $\sum_q\binom{i_q}{2}=x_2+3x_3=18$. In Lean we count labelled
  4-cycles $(p,u,q,w)$, of which there are $\sum_p\sum_q i_q(i_q-1)=23\cdot
  36=828$. We show that their number is divisible by 8 by halving three
  times, along the involutions $p\leftrightarrow q$, $u\leftrightarrow w$
  and $\{p,q\}\leftrightarrow\{u,w\}$. Since $8\nmid 828$, we reach a
  contradiction.
\end{enumerate}
\lean{\#print axioms} reports only \lean{propext}, \lean{Classical.choice}
and \lean{Quot.sound}.

\begin{remark}
Both hypotheses are true; in fact (L) is vacuous, since no
$(3,7)$-graph on 23 vertices exists. What Theorem~\ref{thm:r37cond}
certifies is therefore not the truth of $R(3,7)=23$, which is not in doubt,
but that the parts of the published argument outside (E) and (L) are
correct and complete as a reduction. It also isolates exactly what is
left to formalize: (E) and Lemmas~6--8 of~\cite{GY}. The lower bound of
Lemma~6, Lemma~7 and Lemma~8 rest on Graver and Yackel's Propositions~6
and~7 (an inclusion--exclusion bound on independence numbers) and on the
case analysis of their Appendix~A. For comparison, the Lean development
of Song and Narv\'aez~\cite{SN} assumes $R(3,7)\le23$ outright as an
axiom; Theorem~\ref{thm:r37cond} replaces that assumption by the two
narrower statements (E) and~(L).
\end{remark}

% ===========================================================================
\section{Lower bounds: verified checking of witnesses}\label{sec:lower}\label{sec:witness}

A lower bound $R(s,t)>n$ is certified by one graph on $n$ vertices with no
$s$-clique and no independent $t$-set. Witnesses for the best known bounds
are found by heuristic searches whose output has, in most cases, been
checked only by conventional programs. A proof assistant can check such a
graph with a much smaller trusted base, provided the check is fast enough.

\subsection{The checker}
A graph on $\{0,\dots,n-1\}$ is stored as a list of natural numbers, where
the $v$-th number is the bitmask of the neighbours of $v$ among
$0,\dots,v-1$. Storing only the lower triangle means no symmetry check is
needed. Write $\mathrm{nb}(v)$ for this bitmask. The search function
\[
\mathrm{noClique}(v,P,k)
\]
returns \lean{true} only if there is no $k$-clique inside
$P\cap\{0,\dots,v-1\}$, where $P$ is a bitmask. It walks the vertices from
$v-1$ down to $0$: at vertex $u\in P$ it either includes $u$ (recursing on
$P\wedge\mathrm{nb}(u)$ and $k-1$) or excludes it (recursing on
$P\setminus\{u\}$ and $k$); it returns \lean{true} as soon as fewer than
$k$ candidates remain, counted by an arithmetic popcount. The independent
sets of $G$ are handled by running the same function on the complement
rows $(2^v-1)\oplus\mathrm{nb}(v)$.

\begin{theorem}[\lean{Witness.noClique\_sound}]\label{thm:sound}
If $\mathrm{noClique}(v,P,k)=\mathtt{true}$, there is no set $S$ of $k$
vertices, all less than $v$ and in $P$, such that $x\in\mathrm{nb}(y)$ for
all $x<y$ in $S$. Consequently, if the search succeeds on the rows of a
graph for $s$ and on the complement rows for $t$, then $n<R(s,t)$
(\lean{Witness.lt\_ramsey\_of\_search}).
\end{theorem}

The proof is by induction on $v$. Only soundness is
needed: if the search returned \lean{true} wrongly, the theorem would be
false, so a successful check is a proof.

\subsection{Making the kernel fast}
Kernel evaluation behaves very differently from compiled code, and we
found the following by measurement. Functions defined by structural
recursion are compiled to auxiliary recursors that the kernel unfolds
slowly; writing \lean{noClique}, the row lookup and the popcount directly
with \lean{Nat.rec} and \lean{List.rec} was about twenty times faster.
Natural-number shifts, bitwise operations, powers, \lean{Nat.beq} and
\lean{Nat.blt} are evaluated with arbitrary-precision arithmetic, whereas
\lean{Nat.log2} and \lean{if} on a decidable equality are not, and cost
milliseconds per call. Branching is therefore done with Boolean
\lean{cond}. Finally, the vertices are relabelled in smallest-last order of
the complement before the rows are emitted, a standard heuristic for
keeping clique searches small. The relabelling is
recorded in each file, and a separate script rebuilds the original
adjacency matrix from the Lean rows and the permutation and compares it
with the source file; all files pass.

For compiled evaluation we also define structurally recursive copies of
the three functions, prove them equal to the kernel versions, and run
\lean{native\_decide} on the copies.

\subsection{Results}
Witnesses were taken from two public sources: Exoo's collection of Ramsey
graphs~\cite{ExooWeb}, and the graphs released with the AlphaEvolve
paper~\cite{NaRT}, from a fixed commit of the authors'
repository~\cite{AEgit}. SHA-256 checksums of all downloaded files are in
the repository. Table~\ref{tab:witness} lists the results.

\begin{table}[ht]
\caption{Witness graphs checked in Lean. ``Survey'' is the lower bound in
Table~Ia of~\cite{Rad}, rev.~18. Times are wall-clock seconds on a shared
12-core machine under heavy unrelated load, with several checks running at
once; they indicate orders of magnitude only.}\label{tab:witness}
\small
\begin{tabular}{@{}lllrll@{}}
\toprule
Bound & Source & Mode & Time (s) & Survey & Note \\
\midrule
$R(4,6)\ge 36$  & Exoo      & kernel   & 223  & 36 & \\
$R(5,5)\ge 43$  & Exoo      & kernel   & 233  & 43 & \\
$R(4,7)\ge 49$  & Exoo      & kernel   & 394  & 49 & \\
$R(5,6)\ge 59$  & Exoo      & kernel   & 460  & 59 & \\
$R(3,10)\ge 40$ & Exoo      & kernel   & 478  & 40 & \\
$R(3,11)\ge 47$ & Exoo      & kernel   & 1665 & 47 & \\
$R(3,12)\ge 53$ & AlphaEvolve & kernel & 8558 & 53 & (e) \\
$R(3,13)\ge 61$ & AlphaEvolve & kernel & stopped & 61 & (f) \\
$R(4,9)\ge 73$  & Exoo      & kernel   & not run & 73 & (f) \\
\midrule
$R(3,12)\ge 53$ & AlphaEvolve & compiled & 209 & 53 & \\
$R(3,13)\ge 61$ & AlphaEvolve & compiled & 41 & 61 & (c) \\
$R(3,15)\ge 74$ & AlphaEvolve & compiled & 459 & 74 & \\
$R(3,16)\ge 82$ & Exoo      & compiled & 974 & 82 & \\
$R(3,17)\ge 93$ & AlphaEvolve & compiled & 6275 & 92 & (a) \\
$R(3,18)\ge 100$ & AlphaEvolve & compiled & 13071 & 100 & \\
$R(4,9)\ge 73$  & Exoo      & compiled & 220 & 73 & \\
$R(4,13)\ge 139$ & AlphaEvolve & compiled & 2496 & 139 & \\
$R(4,14)\ge 148$ & AlphaEvolve & compiled & 11994 & 148 & \\
$R(4,15)\ge 163$ & AlphaEvolve & compiled & 23529 & 159 & (a) \\
$R(4,16)\ge 174$ & AlphaEvolve & compiled & 29520 & 170 & (b) \\
$R(4,18)\ge 209$ & AlphaEvolve & compiled & not run & 205 & (b)\,(d) \\
$R(4,19)\ge 219$ & AlphaEvolve & compiled & not run & 213 & (b)\,(d) \\
$R(4,20)\ge 237$ & AlphaEvolve & compiled & not run & 234 & (b)\,(d) \\
$R(4,21)\ge 244$ & AlphaEvolve & compiled & not run & 242 & (a)\,(d) \\
\bottomrule
\end{tabular}

\smallskip
\raggedright
(a) Claimed after the survey revision, in the repository~\cite{AEgit}; not
in~\cite{NaRT} v5 as far as we found.\quad
(b) Claimed in~\cite{NaRT} v5 (April 2026), after the survey revision.\quad
(c) Re-run on 29 November 2026 on an otherwise idle machine, so not
comparable with the other times.\quad
(d) Not run; see the text below the table.\quad
(e) Run alongside two other kernel checks whose combined memory exceeded
the machine's; most of the time was spent paging (about 21 minutes of
processor time in user and system code).\quad
(f) Exceeds Lean's default limit on kernel work (\lean{maxHeartbeats}).
With the limit lifted, the $R(3,13)$ check used more than the machine's
36\,GB of memory within 15 minutes of processor time and was stopped;
$R(4,9)$, on 72 vertices, was not re-run without the limit. Both bounds
are checked by compiled evaluation below.
\end{table}

Every kernel result reports exactly the axioms \lean{propext},
\lean{Classical.choice} and \lean{Quot.sound}. Every compiled result
reports those three and two \lean{native\_decide} axioms, one for the
clique check and one for the independent-set check.

The kernel check of $R(3,10)\ge 40$ raises the Lean lower bound for
$R(3,10)$ from 39 (a circulant found by our own search) to the published
value 40. Exoo's 110-vertex witness for $R(3,20)\ge 111$ was prepared but
not run: a C prototype of the same search needed more than $3\times10^8$
nodes for it without finishing. The AlphaEvolve witnesses for
$R(4,18),\dots,R(4,21)$, on 208 to 243 vertices, were also prepared but not
run. The compiled checks for $R(4,13)$, $R(4,14)$ and $R(4,15)$ (138, 147
and 162 vertices) used about 640, 3500 and 6800 seconds of processor time;
extrapolating from these three points, which is only a rough guide, puts
the four larger checks between about a week and about six months each.
Graphs on 500 or more vertices are out of reach of this method.

% ===========================================================================
\subsection{A corollary from published inequalities}\label{sec:cor}

The survey states, as item 2.3(i), the inequality
\[
R(2k-1,l)\ \ge\ 4R(k,l-1)-3\qquad(l\ge 5,\ k\ge 2),
\]
and its Table~Ia, revision~18, lists $R(4,15)\ge 159$, due to
Nagda, Raghavan and Thakurta~\cite{NaRT}.

\begin{corollary}\label{cor:r716}
$R(7,16)\ge 633$.
\end{corollary}

\begin{proof}
Take $k=4$, $l=16$: $R(7,16)\ge 4R(4,15)-3\ge 4\cdot159-3=633$.
\end{proof}

The survey's Table~IIa, in the same revision, lists $R(7,16)\ge 629$,
which is $4\cdot158-3$ and corresponds to the previous bound $R(4,15)\ge
158$. The same inequality also gives values for two cells that Table~IIa
leaves blank: $R(7,14)\ge 553$ and $R(7,15)\ge 589$. These are
bookkeeping consequences of published results, not new constructions.
Using the larger bound $R(4,15)\ge 163$ claimed in~\cite{AEgit} would give
$R(7,16)\ge 649$; we state the corollary only in terms of the survey's
values.

% ===========================================================================
\section{Experiments that did not improve any bound}\label{sec:neg}

Each experiment in this section was run once, at small scale, in a single
day. The programs were sanity-checked on known cases but have not been
reviewed by anyone other than the author. Where we re-ran something while
preparing this paper, we say so. The details of each experiment are given
in Boxes~\ref{box:sweep}--\ref{box:shearer}, which have the same parts: the
question, the method, the scale, the outcome, its limits, and what was not
done. The text below says what the experiments show together.

\subsection{Searching for better witnesses}

Five experiments looked for graphs that beat a published lower bound. The
largest is the sweep of algebraic Cayley graphs in Box~\ref{box:sweep}. Of
about 150\,000 graphs on up to 1024 vertices, none beats a published bound.
The sweep reproduces 6 of the 31 records on orders up to 110, and on larger
orders 18 graphs tie a published bound in 7 cells (16 graphs in 6 cells
against the newer bound for $R(4,20)$). It also left 324 graphs undecided
at its node limit. A longer re-run resolved 9 of them, all as ties. These
families therefore reach the records often in this range, although they
never pass them.

A graph that ties a record is a natural place to look for an improvement,
and Box~\ref{box:ext} tries to add one vertex to each of the seven distinct
tying graphs. A heuristic search found no extension, while on small test
graphs it found 243 extensions, each re-checked independently. Because the
search is heuristic, the negative result is not evidence that no extension
exists.

Boxes~\ref{box:sphere} and~\ref{box:unital} ask whether the constructions
behind two recent asymptotic results are useful at small orders. Random
sphere graphs, which underlie the bound of Ma, Shen and Xie~\cite{MSX}, are
better than uniformly random graphs in the triangle-free rows but reach
less than half of a record on average. Thinned Hermitian unital graphs,
which give the order of growth of $R(4,k)$~\cite{MV}, fall far below the
published bounds on 63 and 208 vertices. In both cases only raw or random
instances were tried, so the results describe starting points for a
search, not where a search could end. Box~\ref{box:anneal} reports a small
search of that kind. Sixteen short annealing runs did not find a 39-vertex
witness for $R(3,10)\ge40$, which is known to exist, although one run ended
a single triangle away from one.

The boxes also record what was not done, and these are the most direct
next steps. They are to re-examine the 291 undecided graphs of
Box~\ref{box:sweep} that the re-run did not reach, to search for
extensions with a complete method and to test the tying graphs on 233, 404
and 797 vertices (Box~\ref{box:ext}), and to try optimized rather than
random splits and the case $q=5$ for the unital graphs
(Box~\ref{box:unital}).

\subsection{Constraints for upper bounds}

Box~\ref{box:shearer} asks whether probabilistic lower bounds on the
independence number strengthen the edge-counting ladder of
Section~\ref{sec:edges}. Shearer's bound alone gives $R(3,4)\le9$ and
$R(3,5)\le14$, which are exact, and weaker bounds up to $R(3,10)\le46$.
Added to the ladder, it changes none of the ladder's bounds up to
$R(3,12)$. The published upper bounds rest on exact minimum-edge numbers
obtained by enumeration, and neither probabilistic method supplies them.

\begin{expbox}{A sweep of Cayley graphs}{box:sweep}
\begin{fields}
\item[Question] Do simple algebraic families contain graphs that beat a
published lower bound?
\item[Method] We searched two families on orders 5 to 1024. The first
consists of graphs on a finite field in which $x\sim y$ when $x-y$ lies in
a chosen union of cosets of the subgroup of $d$-th powers, $d\le 12$ (this
includes the Paley graphs). The second consists of circulant graphs on
composite orders whose connection set is invariant under a multiplier
group with at most 10 orbits. For each graph the exact clique and
independence numbers were computed, using vertex transitivity, and
compared with a table of published bounds closed under the survey's
general inequalities 2.3(e), (g), (h) and (i).
\item[Scale] We evaluated every graph in both families in the stated
range, with a node limit of $3\times10^7$ per exact computation. In all,
149\,773 graphs were evaluated, 10\,757 in the first family and 139\,016
in the second, of which 15\,286 have order at most 110. Some are
isomorphic to one another, since the generator removes duplicates only
within each order and only by connection set. The runs on orders 111 to
1024 logged only graphs that matched or beat the table, so we counted them
afterwards by re-running the deterministic generator. On orders up to 110,
where every graph was logged, the regenerated lists agree with the logs
exactly.
\item[Outcome] No graph beats a published bound. On orders up to 110, 6 of
the 31 records in range are reproduced, namely $R(3,3)$, $R(3,4)$,
$R(3,5)$, $R(3,9)$, $R(4,4)$ and $R(6,6)$. On orders 111 to 1024, 18
graphs tie a published bound, in 7 cells: $R(4,12)\ge128$,
$R(4,17)\ge200$, $R(4,20)\ge234$, $R(6,16)\ge434$, $R(7,11)\ge405$,
$R(8,8)\ge282$ and $R(10,10)\ge798$. Against the newer bound
$R(4,20)\ge237$~\cite{NaRT} the $R(4,20)$ ties are no longer ties, which
leaves 16 graphs in 6 cells. Apparent improvements for $R(10,14)$,
$R(4,25)$ and $R(11,11)$ were all caused by cells missing from the table.
\item[Limits] In all, 324 graphs of order 111 to 1024 (and 2 of order at
most 110) reached the node limit and were left undecided. The table of
bounds is only as complete as our reading of the survey, and cells bounded
only in its text could be missing. The scoring program ignores cells with
a parameter of 64 or more.
\item[Re-run] While preparing this paper we re-generated the table (the
result is identical to the one used) and re-ran the 324 undecided graphs
with the node limit raised to $10^9$. We stopped this after
2\,h\,45\,min, having processed about 33 of the 324 graphs. Of these, 9
were resolved, all as ties with published bounds ($R(4,22)\ge314$ three
times, $R(5,22)\ge492$ once, $R(6,17)\ge548$ twice, $R(6,18)\ge614$ three
times), and 12 remained undecided. The other 291 were not re-examined.
\end{fields}
\end{expbox}

\begin{expbox}{One-vertex extensions of record-tying graphs}{box:ext}
\begin{fields}
\item[Question] Can a graph that ties a record be extended by one vertex,
beating the record by one?
\item[Method] A new vertex with neighbourhood $X$ extends $G$ exactly when
$X$ contains no maximum clique of $G$ and meets every maximum independent
set. We listed all maximum cliques and maximum independent sets and
searched for $X$ with WalkSAT, four minutes per graph.
\item[Scale] We tested the record-tying graphs of Box~\ref{box:sweep}
(seven distinct graphs). As a sanity check we also tested about 350 small
graphs, of which 243 were extended (each extension re-checked
independently), while records such as the Paley graph on 17 vertices were
correctly not extended.
\item[Outcome] No extension was found. The best assignments left about
213, 101, 34\,600 and 3\,800 constraints violated for the graphs on 127,
199, 281 and 433 vertices.
\item[Limits] The search is heuristic, so ``not found'' is not a proof
that no extension exists. On the larger graphs only one restart fitted in
the time allowed.
\item[Not done] The graphs on 233, 404 and 797 vertices had too many
maximum sets to list and were not tested. A complete method (an exact
solver, or a symmetric ansatz for $X$) was not tried.
\end{fields}
\end{expbox}

\begin{expbox}{Random sphere graphs as starting points}{box:sphere}
\begin{fields}
\item[Question] Ma, Shen and Xie~\cite{MSX} improved Erd\H{o}s's lower
bound for off-diagonal Ramsey numbers with random geometric graphs on a
sphere. Are such graphs better than uniformly random graphs at small
orders?
\item[Method] We placed $N$ random points on the unit sphere in dimension
$d$ and joined two points when their inner product exceeds a threshold
chosen to give a target edge density. We write $d=0$ for the uniformly
random graph of the same density. Clique and independence numbers were
computed exactly.
\item[Scale] We sampled orders 6 to 100, dimensions 2, 3, 4, 6, 8, 12, 20
and 40, thirteen densities and 30 seeds each, 333\,449 graphs in all.
\item[Outcome] No random graph of either kind matches a record, and on
average they reach 45--49\% of it. Sphere graphs beat uniform ones in 21
of 27 cells and tie in 6. The gain is concentrated in the triangle-free
rows and grows with $l$ (for example $R(3,17)$, 46 against 30), with
dimensions 3 and 4 best. Near the diagonal there is no gain.
\item[Limits] These are raw samples with no local improvement, so the
comparison is between starting points, not between what optimization can
reach.
\end{fields}
\end{expbox}

\begin{expbox}{A 39-vertex witness for $R(3,10)\ge 40$}{box:anneal}
\begin{fields}
\item[Question] Can a cheap annealing search rediscover a witness for
$R(3,10)>39$? (Exoo found one, see~\cite{Rad}.)
\item[Method] We ran simulated annealing on 39 vertices from two kinds of
start, a random maximal triangle-free graph, or points on a sphere joined
when nearly antipodal, with the points annealed first.
\item[Scale] The first version of the program was run eight times for 15
minutes. The improved version (annealed temperature, triangles penalized
with weight 5 instead of forbidden) had never been run at this size. We
ran it while preparing this paper, eight times for 15 minutes, three from
random and five from geometric starts.
\item[Outcome] Neither version found a witness. With the first version the
best counts of independent 10-sets reached were 2\,484 to 5\,966 from
random starts and 430 to 2\,533 from geometric starts. Its discrete phase
ran at a fixed low temperature and barely moved. With the improved version
the best costs ($5\times$triangles $+$ independent 10-sets) were 2, 5 and
10 from random starts and 12 to 16 from geometric starts, and one random
run ended with a single triangle and no independent 10-set. In contrast to
the first version, random starts did as well as or better than geometric
ones.
\item[Limits] There were sixteen short runs in total, and the costs of the
two versions are not directly comparable.
\end{fields}
\end{expbox}

\begin{expbox}{Hermitian unital graphs for $R(4,k)$}{box:unital}
\begin{fields}
\item[Question] The graphs of Mattheus and Verstra\"ete~\cite{MV}, which
give the asymptotic order of $R(4,k)$, are built from the Hermitian
unital. Are they competitive at small orders?
\item[Method] Vertices are the secant lines of the Hermitian unital over
$\mathbb{F}_{q^2}$, adjacent when they meet on the unital. The graph is a
union of $q^3+1$ cliques of size $q^2$. Each clique is split at random
into two halves and only edges between halves are kept, which removes
every $4$-clique.
\item[Scale] We made 2\,000 random thinnings for $q=3$ (63 vertices) and 6
for $q=4$ (208 vertices).
\item[Outcome] For $q=3$ the independence number was 13 to 18, giving at
best $R(4,14)>63$ against the published $R(4,14)\ge148$. For $q=4$ it was
31 or 32, giving $R(4,32)>208$, far below published bounds.
\item[Limits] Only random splits were tried, not optimized ones.
\item[Not done] The case $q=5$ (525 vertices) was not run.
\end{fields}
\end{expbox}

\begin{expbox}{Probabilistic constraints in the edge-counting ladder}{box:shearer}
\begin{fields}
\item[Question] Do lower bounds on the independence number from the
hard-core model or from Shearer's method add useful constraints to the
ladder of Section~\ref{sec:edges}?
\item[Method] In a $(3,k)$-graph any guaranteed lower bound
$\alpha\ge\sum_v f(d(v))$ gives the linear constraint
$\sum_v f(d(v))\le k-1$ on degree counts. We tried the hard-core occupancy
bound of Davies, Jenssen, Perkins and Roberts~\cite{DJPR} and Shearer's
recursion $g(0)=1$, $g(d)=(1+(d^2-d)g(d-1))/(d^2+1)$~\cite{She}.
\item[Outcome] At small degrees the hard-core bound is much weaker than
Shearer's (at degree 9, $0.118$ against $0.196$). Shearer's bound alone
gives $R(3,4)\le9$ and $R(3,5)\le14$ (both exact) and $R(3,6)\le19$,
$R(3,7)\le25$, $R(3,8)\le32$, $R(3,9)\le39$ and $R(3,10)\le46$. Added to
the ladder, it changes none of the ladder's bounds up to $R(3,12)$.
\item[Limits] The published upper bounds rest on exact minimum-edge values
obtained by enumeration, which neither method supplies.
\end{fields}
\end{expbox}

% ===========================================================================
\section{Conclusion and open directions}\label{sec:future}\label{sec:concl}

The small two-colour Ramsey numbers with short human proofs, up to and
including $R(3,6)=18$, are now proved in Lean from the definition, using
only Lean's three standard axioms, and the proof of $R(3,6)\le 18$ needs no
computer search. For $R(3,7)=23$ the published argument is formalized
except for two clearly stated parts. For lower bounds, a clique search
proved sound in Lean turns published witness graphs into Lean theorems,
checked either by the kernel alone or by compiled evaluation. None of this
changes what is known about Ramsey numbers; it changes how much of what is
known rests on a small trusted base. The experiments of
Section~\ref{sec:neg}, all negative, record simple approaches that need not
be repeated at the same scale.

Two directions remain open.

\paragraph{$R(3,7)\le 23$} This is the remaining exact value with a
pencil-and-paper proof~\cite{GY}. As explained in
Section~\ref{sec:r37pub}, that proof has a short counting core and two
long parts, one of which is only sketched in print.
Theorem~\ref{thm:r37cond} formalizes the rest. What remains is to
formalize Graver and Yackel's Propositions~6 and~7 and Lemmas~6--8 (which
discharge hypothesis (L)), and to write out and formalize a proof of
$e(3,6,17)\ge40$ (hypothesis (E)). An alternative route for either
hypothesis is to check an external certificate in Lean, as has been done
for SAT proofs~\cite{Sze} and for flag-algebra bounds~\cite{JPHOY}.

\paragraph{Larger witnesses} Kernel checking currently reaches graphs of
about 50 vertices, and is limited by memory rather than time: the
60-vertex witness for $R(3,13)$ needed more than 36\,GB. Compiled
evaluation reaches about 170 vertices in hours; the $R(4,k)$ witnesses on more than 200 vertices are
beyond it in practice. Better pruning (colouring bounds) inside the verified search
would extend this.

% ===========================================================================
\section*{Data and code availability}\label{sec:repro}

All Lean sources, witness files with checksums, the experiment programs,
their raw outputs and the scripts that generate the Lean witness files are
in the accompanying repository,
\url{https://github.com/mayankkejriwal/small-ramsey-lean}; this paper
describes commit \texttt{8b95565}. There the Lean library is called
\lean{SmallRamsey}. The Lean files build with Lean~4 v4.36.0 and Mathlib
v4.36.0. The core development was rebuilt from the repository on
30 November 2026, and every main theorem reports only the axioms
\lean{propext}, \lean{Classical.choice} and \lean{Quot.sound}. The witness
checks were run between 28 November and 1 December 2026; their logs are in
the repository.

\section*{Use of AI tools}
The Lean development, the experiment programs and the drafting of this
paper were carried out with assistance from Claude (Anthropic). All
theorems are checked by Lean as described in Section~\ref{sec:setup} (the
compiled checks also trust Lean's compiler), the witness files are
cross-checked against the published graphs (Section~\ref{sec:witness}),
and literature claims and bibliography entries were checked against the
primary sources. The author is responsible for the content.

% ===========================================================================
\bibliographystyle{plainurl}
\bibliography{references}

% ===========================================================================
\appendix
\section{Definitions and background}\label{app:prelim}

For completeness we state here the problem and every definition the paper
uses, and summarize the Lean notions involved. Nothing in this appendix is
new.

\subsection{Graphs, cliques and independent sets}
A (simple) \emph{graph} $G$ consists of a finite set $V$ of vertices and a
set of edges, each an unordered pair of distinct vertices; $u$ and $v$ are
\emph{adjacent}, written $u\sim v$, when $\{u,v\}$ is an edge. The
\emph{order} of $G$ is $|V|$. The \emph{neighbourhood} $N(v)$ is the set of
vertices adjacent to $v$, and the \emph{degree} of $v$ is $d(v)=|N(v)|$;
$G$ is \emph{$r$-regular} if every degree equals $r$. The
\emph{complement} $G^c$ has the same vertices, with $u\sim v$ in $G^c$
exactly when $u\ne v$ and $u\not\sim v$ in $G$. A \emph{clique} is a set of
pairwise adjacent vertices and an \emph{independent set} a set of pairwise
non-adjacent vertices; a $k$-clique has $k$ vertices. The independent sets
of $G$ are the cliques of $G^c$. A \emph{triangle} is a $3$-clique, and $G$
is \emph{triangle-free} if it has none. In a triangle-free graph every
neighbourhood $N(v)$ is an independent set. $K_n$ denotes the complete
graph on $n$ vertices.

\subsection{Ramsey numbers}
\begin{definition}
For positive integers $s,t$, the \emph{Ramsey number} $R(s,t)$ is the least
$n$ such that every graph on $n$ vertices contains an $s$-clique or an
independent set of size $t$.
\end{definition}

Equivalently, colour each edge of $K_n$ red or blue: $R(s,t)$ is the least
$n$ such that every such colouring has a red $K_s$ or a blue $K_t$. (Take
the red edges as the edges of $G$.) Ramsey's theorem states that $R(s,t)$
exists for all $s,t$. Exchanging $G$ and $G^c$ shows $R(s,t)=R(t,s)$, and
$R(2,t)=t$, since a graph with no edge on $t$ vertices is an independent
$t$-set. The three-colour number $R(3,3,3)$ is the least $n$ such that every
colouring of the edges of $K_n$ with three colours contains a triangle with
all edges of one colour.

The property ``every graph on $n$ vertices has an $s$-clique or an
independent $t$-set'' is monotone in $n$: if it holds for $n$ it holds for
all larger $n$, because one can restrict to $n$ of the vertices. Hence:
\begin{itemize}
\item an \emph{upper bound} $R(s,t)\le n$ is a proof that every graph on
  $n$ vertices has an $s$-clique or an independent $t$-set;
\item a \emph{lower bound} $R(s,t)\ge n+1$, also written $R(s,t)>n$, is
  certified by a single graph on $n$ vertices with no $s$-clique and no
  independent $t$-set. Such a graph is an \emph{$(s,t)$-graph}, and when it
  is used in this way we call it a \emph{witness}.
\end{itemize}
Determining $R(s,t)$ exactly needs both. A lower bound is certified by
one explicit graph and is easy to check in principle, while an upper bound
is a statement about all graphs of a given order.

\subsection{Facts used in the proofs}
\begin{itemize}
\item \emph{Recurrence} (Erd\H{o}s and Szekeres). $R(s,t)\le
  R(s-1,t)+R(s,t-1)$ for $s,t\ge2$. Pick a vertex $v$ in a graph on
  $R(s-1,t)+R(s,t-1)$ vertices; either $v$ has at least $R(s-1,t)$
  neighbours, among which there is an $(s-1)$-clique (completed by $v$) or
  an independent $t$-set, or $v$ has at least $R(s,t-1)$ non-neighbours,
  and symmetrically.
\item \emph{Parity improvement} (Greenwood and Gleason~\cite{GG}). If
  both $R(s-1,t)$ and $R(s,t-1)$ are even, the inequality is strict: in a
  graph of the critical order every degree would have to be odd, and a
  graph with an odd number of vertices cannot have all degrees odd.
\item \emph{Degree bounds in a $(3,k)$-graph.} If $G$ is triangle-free
  with no independent $k$-set and has $n$ vertices, then $d(v)\le k-1$
  (since $N(v)$ is independent) and the non-neighbourhood of $v$ has at
  most $R(3,k-1)-1$ vertices, so $d(v)\ge n-R(3,k-1)$. These are the
  bounds used in Step~1 of Theorem~\ref{thm:r36} and in
  Section~\ref{sec:edges}.
\end{itemize}

\subsection{Minimum-edge numbers}
A \emph{$(3,k)$-graph} is a triangle-free graph with no independent set of
size $k$, and $e(3,k,n)$ is the least number of edges of a $(3,k)$-graph on
$n$ vertices (defined when one exists, that is, when $n<R(3,k)$). Lower
bounds on $e(3,k,n)$ are the input to the edge-counting method of
Section~\ref{sec:edges}: if the counting identity~\eqref{eq:gy} would force
a non-neighbourhood to have fewer edges than $e(3,k-1,\cdot)$ allows, the
graph cannot exist.

\subsection{Cayley and circulant graphs}
Let $\Gamma$ be a finite abelian group and $C\subseteq\Gamma\setminus\{0\}$
a set with $C=-C$. The \emph{Cayley graph} on $\Gamma$ with
\emph{connection set} $C$ has vertex set $\Gamma$, with $x\sim y$ when
$x-y\in C$. It is vertex-transitive, which makes its clique and
independence numbers much cheaper to compute: it suffices to search for
cliques through the vertex $0$. A \emph{circulant} graph is a Cayley graph
on the cyclic group $\mathbb{Z}_n$. For a prime power $q\equiv1\pmod 4$,
the \emph{Paley graph} is the Cayley graph on the additive group of the
field $\mathbb{F}_q$ whose connection set is the set of non-zero squares.
These are the families searched in Box~\ref{box:sweep}.

\subsection{Lean}
Lean~4 is an interactive theorem prover based on dependent type theory.
Definitions, statements and proofs are written in Lean's language, and every
proof is checked by a small program, the \emph{kernel}; Mathlib is Lean's
community library of mathematics. In Lean the statement ``every graph on
$n$ vertices has an $s$-clique or an independent $t$-set'' is the
proposition \lean{RamseyProp s t n} of Section~\ref{sec:setup}, where
\lean{Fin n} is the set $\{0,\dots,n-1\}$, \lean{G.CliqueFree s} says that
$G$ has no $s$-clique, and \lean{compl G} is the complement. The number
$R(s,t)$ is \lean{ramsey s t}, the least $n$ satisfying \lean{RamseyProp s
t n}; Lean's \lean{sInf} returns $0$ on the empty set, so this definition is
meaningful only together with Ramsey's theorem, which we prove. The
three-colour number is defined in the same way, from colourings $c$ of the
pairs of vertices with values in $\{0,1,2\}$.

A theorem in Lean may depend on \emph{axioms}, statements accepted without
proof. The command \lean{\#print axioms} lists all axioms a theorem uses,
directly or through the results it relies on. Mathlib's mathematics uses
three: propositional extensionality (\lean{propext}), the axiom of choice
(\lean{Classical.choice}) and the soundness of quotients
(\lean{Quot.sound}). A theorem whose list contains only these three is
proved from the definitions, with no unproved assumption.

A statement about a finite object, such as ``this graph has no 4-clique'',
can be proved by running a decision procedure. With \lean{decide
+kernel} the kernel itself evaluates the procedure, so the result is as
trustworthy as any other kernel-checked proof, but evaluation inside the
kernel is slow and memory-hungry. With \lean{native\_decide} the procedure
is compiled to machine code and run, which is much faster; the result is
then accepted as an auxiliary axiom, listed by \lean{\#print axioms}, so it
also relies on the correctness of Lean's compiler and runtime. Lean also
limits the amount of work a single declaration may take
(\lean{maxHeartbeats}); this is a resource limit and does not affect what
a successful check proves.

\end{document}